# Tilted-Vat Photopolymerization for High-Density Heterogeneous Lattice Architectures with Functional Integration

Yujie Shan[1]†, Yizhuo liu[1]†, Junyu Hua[1], Zixiang Zhou[2], Shaocheng Wu[2], Junfei Li[2], and Huachao Mao[1*]

Purdue University, West Lafayette, IN 47906, USA

*Corresponding Author: Huachao Mao, e-mail: mao145@purdue.edu

## Abstract

Architected lattice structures provide exceptional mechanical, fluidic, and functional performance by combining precisely programmable porosity with complex cellular networks. Vat photopolymerization (VPP) is the most widely adopted technique for lattice manufacturing. However, overcuring caused by cross-pixel energy scattering and curing-depth penetration leads to unintended solidification of trapped resin and pore closure during the fabrication of complex lattice architectures. Here, we introduce a tilted-vat photopolymerization (t-VPP) process coupled with a unit-cell block slicing strategy that enhances resin drainage, suppresses dose accumulation within confined pores, and enables rapid construction of heterogeneous lattice architectures. This approach can produce lattices containing confined voids as small as 40 μm (2-pixel) lateral pores and 20 μm vertical gaps, while maintaining relative densities exceeding 50%. The method further scales to centimeter-scale components with excellent geometric fidelity. Our t-VPP 3D printing method remains fully compatible with standard photocurable resins spanning a wide range of viscosities and unlocks new opportunities for lattice-based composite systems, including fluidic transport networks, acoustic metamaterials, and multimaterial architectures. The resulting high-density lattice architecture provides a robust three-dimensional backbone for functional integration, enabling selective retention, transport, and spatial programming of materials that are otherwise impractical to process directly by VPP.

# Introduction

Lattice and porous architectures, formed by periodic networks of interconnected struts and voids, have become a versatile class of materials with precisely programmable mechanical and functional performance. Their exceptional lightweight characteristics, high stiffness-to-weight ratios, controlled deformation modes, and energy absorption capabilities make them valuable in aerospace structures, protective systems, battery systems, biomedical scaffolds, and next-generation metamaterials [1–5]. Beyond these structural roles, the intrinsic porosity of lattice architectures enables them to function as heterogeneous three-dimensional backbones for functional integration, where the geometry, connectivity, and confinement of internal voids govern fluid transport, performance exchange, mass storage, and biological interactions [6,7]. The performance of these architectures depends sensitively on the geometric fidelity of their hollow regions [8]. In particular, relatively high-density lattices with ultra-small voids (<100 μm) enable unprecedented combinations of stiffness and functional properties. As advanced applications increasingly demand centimeter-scale lattices with micrometer-level control over confined pores and gap dimensions, the ability to reliably fabricate such structures has become a central challenge in architected materials design [9]. Consequently, developing fabrication strategies that can produce programmable heterogeneous lattices with ultra-small, well-confined voids is now essential for enabling the next generation of high-performance structural and multifunctional systems.

Several additive manufacturing processes have been investigated for lattice, channel, and porous architectures [10–29], exhibiting diverse capabilities and limitations, as summarized in Supplementary Table S1. Vat photopolymerization (VPP) has emerged as a promising approach due to its excellent resolution, smooth surface quality, and compatibility with low-cost hardware and photopolymer materials [30–33]. However, conventional VPP processes suffer from severe overcuring issues [34–36], where light exposure is inherently cumulative. As shown in Fig. 1a (insets i-ii), a designed lattice with 100 µm voids and 50% density exhibits complete pore closure under standard priting conditions (i), and remains partially obstructed even after parameter optimization (ii). Figure 1b shows that excess photopolymerization can occur beyond the multiple printed layers, leading to these overcuring issues. This dose accumulation effect mainly happens in regions adjacent to previously cured features or within partially enclosed geometries, imposing a trade-off between print resolution, build speed, and structural integrity. Several strategies have been explored to mitigate these challenges, including exposure and slicing parameter optimization [37], optical penetration control via absorbers or wavelength tuning [17], rotation-assisted printing [38], dose-regulated curing along the build direction [18], and some other hybrid fabrication approaches [39]. However, these methods typically involve trade-offs in processing window, build speed, material compatibility, alignment accuracy, or system complexity, limiting their applicability to large-area, controllable-density lattice architectures with finely confined microscale features.

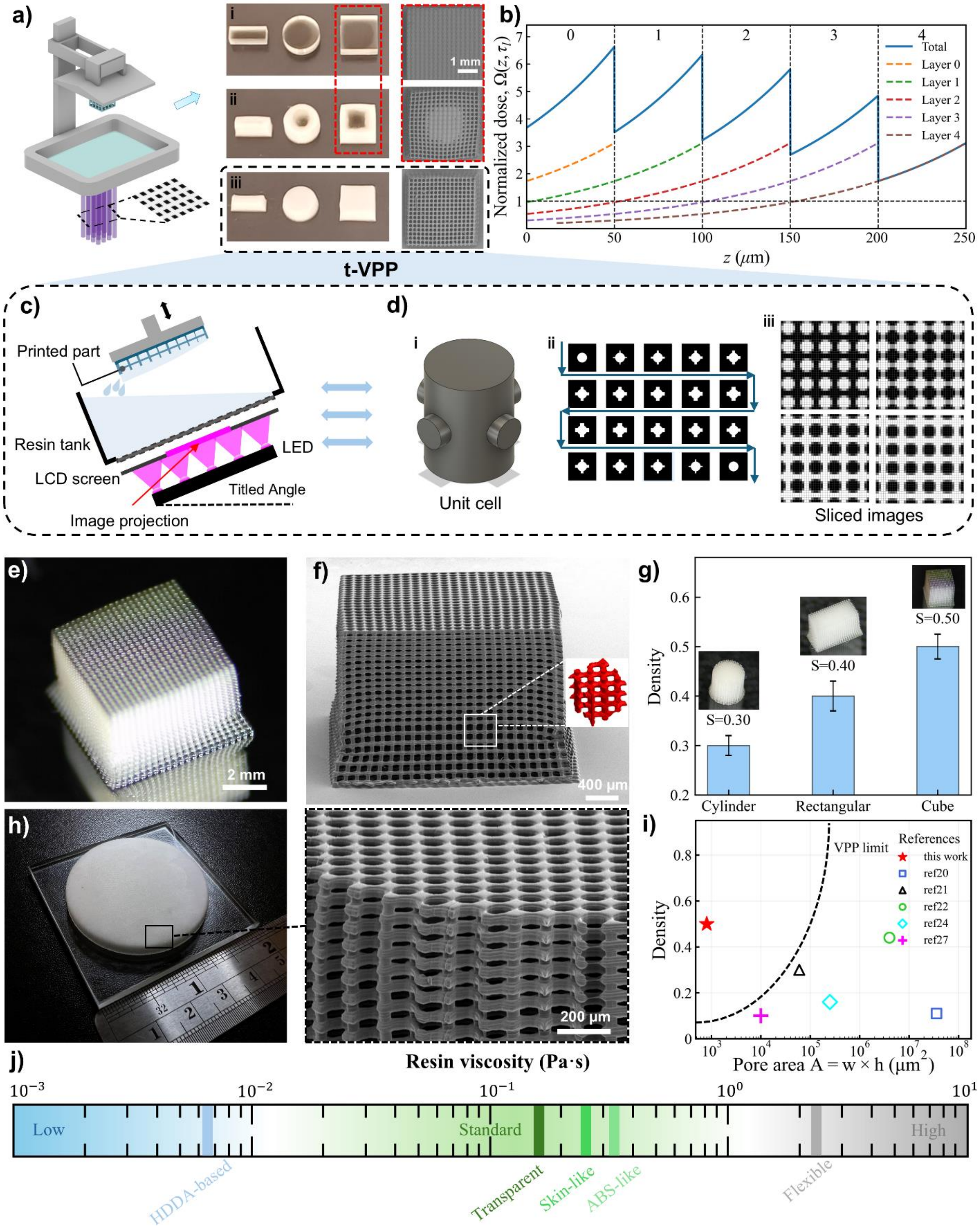

Figure 1. (a) Conventional VPP printing of lattice structures (b) Normalized light dose associated with individual projections and the accumulated dose along the building direction. (c) Schematic illustration of the t-VPP printing process. (d) Unit-cell redesign strategy and lattice infill slicing scheme. (e) Printed lattice sample by t-VPP and (f) SEM image showing well-confined microscale voids. (g) Complex lattice

architectures printed with controlled solidities. (h) A centimeter-sized lattice sample with an enlarged side view. (i) Comparison of printed lattice structures reported in the literature in terms of feature size and density. (j) Resin viscosity regimes across material applications printable by t-VPP.

In this work, we introduce a tilted-vat photopolymerization (t-VPP) in combination with a periodic unit-cell block design strategy to address the fundamental overcuring and growth anisotropy that limit conventional VPP, as shown in Figs. 1c and 1d. In our t-VPP process, a controlled tilting angle is applied to the printing system to introduce gravity-assisted resin flow that overcomes surface tension. This approach mitigates liquid entrapment and largely reduces the effective curing depth within confined porous regions. By incorporating the redesigned unit-cell lattice, this system successfully fabricated the designed lattice structures (see inset (iii)). Figures 1e and 1f demonstrate that our method reliably forms well-confined micro-scale voids that remain open across the entire lattice, enabling the fabrication of heterogeneous architectures with spatially varying pore and gap dimensions, allowing precise control of the relative density up to 50%, as shown in Fig. 1g. Our t-VPP printing process further scales to centimeter-level lattice components (4 cm) with uniform geometry (Fig. 1h), demonstrating robustness across larger build areas. A broader comparison with existing reports (Fig. 1i) highlights that the t-VPP strategy substantially extends the printable range of pore sizes and solidities beyond those achievable with conventional VPP. This method can be fully compatible with commercial resins without requiring customized formulations. As shown in Fig. 1j, a wide range of photocurable resins with different viscosities are directly processed using this approach. Its integration into existing VPP platforms enables both commercial developers and research users to adopt the process easily, supporting the broader use of VPP for next-generation lattice and porous material manufacturing.

The ability to fabricate lattice architectures with ultra-small pitch and densely packed unit cells substantially expands their potential in advanced structural and multifunctional systems. Such finely architected lattices enable high specific strength and programmable deformation, while simultaneously providing well-confined three-dimensional backbones for fluid transport, functional material infiltration, and spatially programmed integration. By achieving lattice densities exceeding one-thousand-unit cells per square centimeter, this class of lattice architectures offers unprecedented design freedom for coupling multifunctional performance with fluidic, acoustic, and composite functionalities within a single structure.

# Results

## Tilted Vat Photopolymerization (t-VPP) platform for high-resolution lattice fabrication

To enable the fabrication of high-resolution and controlled-density lattice architectures with well-defined micro-scale voids, we developed a tilted vat photopolymerization (t-VPP) platform that extends conventional bottom-up VPP setup by introducing controlled tilting of the curing system (Fig. 2a). Unlike standard VPP configurations, the tilted geometry modifies both resin drainage and curing conditions during layer-by-layer formulation, providing additional degrees of freedom for lattice printing. Two t-VPP configurations were implemented (See Supplementary Video S1). In the fixed-tilting configuration, a constant tilting angle was introduced. This simple modification requires no active hardware control and is fully compatible with commercial VPP printers. When the printing platform is tilted by approximately 11 degrees during exposure, a gravity-assisted drainage force equivalent to about 0.2 g can be achieved. In addition, each printing layer is assigned to an extended waiting period before the next exposure, allowing trapped resin to drain and refill more effectively. The combined effect significantly reduces the amount of residual resin remaining in micro-scale cavities before exposure. The simulation on resin flow behavior are provided in the following Mechanism section and the detailed printing parameters can be found in Supplementary Table S2. In the controlled-tilting configuration, the tilting angle can be dynamically adjusted during the printing process, allowing spatially varying exposure and drainage conditions to be programmed across the build volume and unit cell dimensions. This capability is particularly beneficial for fabricating heterogeneous and gradient lattice structures, where local density and pore geometry must be precisely controlled (Fig. 2b).

Supplementary Note S1 indicates that the photopolymer exhibits different growth behavior along the lateral and vertical printing directions. This anisotropic curing response is a major cause of overcuring and geometric distortion when feature sizes approach the pixel scale. To compensate for this directional growth, the unit-cell geometry (see Fig. 1d) was redesigned by adjusting the diameter ratio between the vertical and lateral members. Along with this redesign, we developed a slicing algorithm that constructs the entire lattice directly from these repeated unit-cell blocks, as shown in the following section. This approach avoids the need for manually modeling large lattice volumes and prevents excessive file size while enabling rapid generation of pixel-controlled sliced images for VPP printing.

With further optimization of the unit-cell geometry and layer exposure parameters, the t-VPP method can produce lattices with feature sizes near the pixel limit. As demonstrated in Fig. 2c, a five-pixel unit-cell design was used to fabricate multiple samples with lateral pore sizes as small as 2-3 pixels, corresponding to physical dimensions of approximately 40, 50, and 60 µm. In addition, Fig. 2d shows another printed sample with vertical gap distances ranging from 20 to 100 µm by incorporating multiple pixel-defined designs along the unit-cell height. These results indicate that the tilted-VPP process increases resin refreshment to the point where the conventional concept of curing depth is no longer restrictive for porous structures. Although the measured curing depth of the commercial resin is approximately 85 µm, the t-VPP method successfully produced vertical gaps as small as 20 µm, substantially smaller than the theoretical penetration depth with a 3.5 s curing time per layer (Fig. 2d).

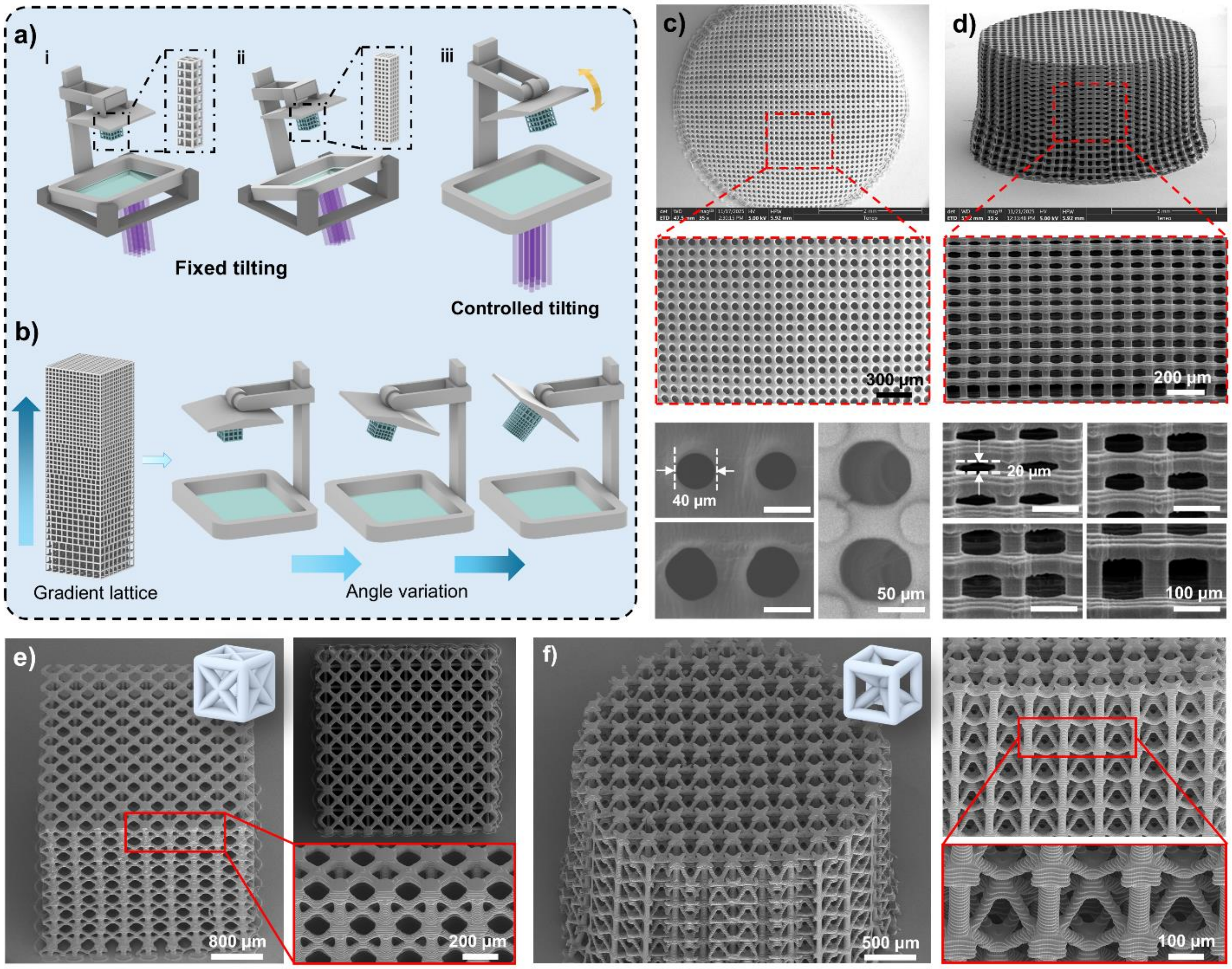

Figure 2. (a) Schematic illustration of the t-VPP process, including fixed tilting and controlled tilting configurations for complex lattice architectures fabrication. (b) Printed gradient lattice by controlled tilting, where lattice density and pore geometry are programmed. (c,d) SEM images of printed lattice samples, showing well-defined features from the top and side views. Insets highlight the achieved void sizes down to 20-40 µm on lateral and vertical directions. (e,f) t-VPP-printed lattice structures with different unit-cell geometries.

According to the Beer-Lambert law, light attenuation follows:

$$I(z) = I_0 \times e^{-\alpha z} = I_0 \times e^{-z/h_a}$$

where $h_a = 1/\alpha$ is the penetration depth. Previous studies [17] have suggested that the minimum printable gap distance in vat photopolymerization is fundamentally limited by the resin’s penetration depth, typically expressed as $H_{min} = 2.3h_a = 2.3/\alpha$, which predicts that feature heights smaller than approximately two penetration depths will undergo unintended cross-layer curing. For the commercial transparent resin used in this work, the measured penetration depth is $h_a = 85\ \mu m$, yielding a predicted minimum printable height of about 196 µm. In contrast, the tilted-vat photopolymerization process breaks this limit, with gravity-assisted resin drainage and continuous resin refreshment inside confined voids to significantly suppress energy accumulation.

Experimentally, we fabricated vertical gaps as small as 20 μm, corresponding to an effective minimum height of only:

$$H_{\min}^{our} = 0.23h_a.$$

This represents nearly 10 times improvement of vertical gap printing resolution with conventional VPP printing. The results also indicate that when resin flow is actively enhanced, the classical curing-depth model no longer dictates the resolution limit for porous lattice structures, allowing t-VPP to achieve feature sizes far below the theoretical constraint, as further discussed in Supplementary Note S2. Our t-VPP platform also supports a wide range of unit-cell designs. In Figs. 2e and 2f, Body-Centered Cubic (BCC) and Face-Centered Cubic (FCC) lattices were printed with consistent structural integrity. This geometric versatility establishes t-VPP as a robust and adaptable platform for high-resolution lattice fabrication.

## Lattice structure design and generation methodology

To design functional lattice structures within complex geometries, a novel image processing-based infilling method was developed to replace the conventional 3D modeling approach. Traditional methods require the embedded unit cell CAD model throughout the three-dimensional geometry, which becomes computationally expensive and memory-intensive when dealing with high-density lattices. In contrast, the proposed method operates entirely in the two-dimensional image plane during the slicing stage, significantly reducing the data size and computation required.

As illustrated in Fig. 3, the 3D unit cell, such as a cross-cell, is first sliced into $m$ layers, each with thickness $t$. Each layer is rasterized into an $n \times n$ pixel image representing solid and void regions in binary form. The complex target geometry to be filled is also sliced using the same layer thickness t, generating $M$ layers, each rasterized into an $N \times N$ pixel image. Note $N$ is much larger than $n$ ($N >> n$). For each layer, a template image with $N \times N$ pixels is created by tiling the $n \times n$ pixel pattern of the unit cell repeatedly until the entire area is filled. The infilling process is realized by performing a pixel-wise multiplication between this tiled lattice template and the corresponding slice of the target geometry. It means the pixel will be printed only if both the lattice and geometry contain solid material at that location. This pixel-wise operation produces a masked infill pattern confined within the boundaries of the geometry for each layer. By stacking all $M$ resulting mask images along the building direction, the full 3D infilled structure can be reconstructed.

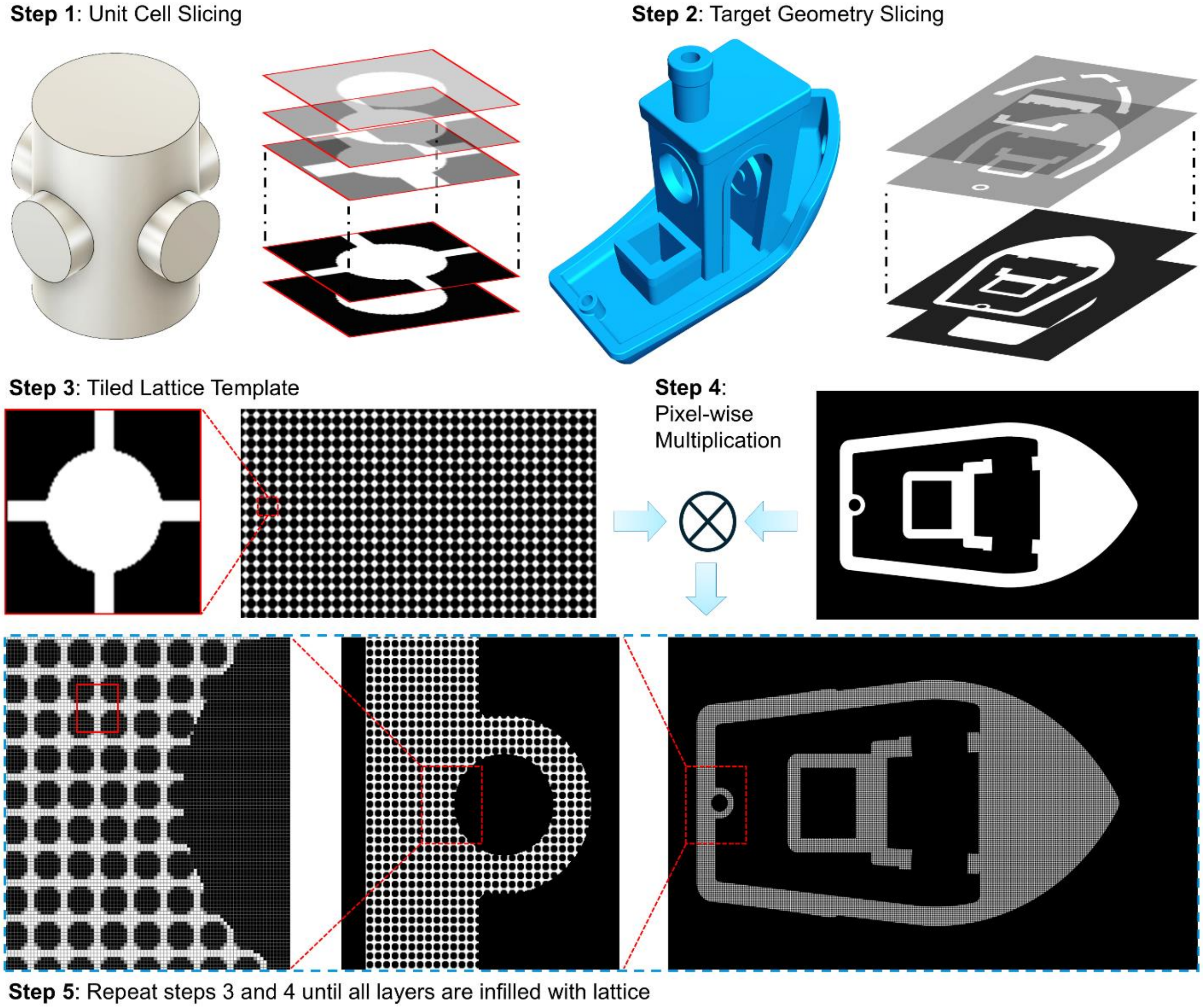

Figure 3. The design method: A 3D lattice unit cell (Step 1) is first sliced into 2D binary images at the desired layer thickness. The target complex geometry (Step 2) is sliced into corresponding 2D binary masks. Each unit-cell slice is tiled across the image plane to generate a periodic lattice template (Step 3). A pixel-wise multiplication between the tiled lattice template and the geometry slice yields the final lattice infill pattern for that layer. Repeating this operation across all layers produces a high-density lattice structure inside the complex 3D geometry without generating or storing a large 3D lattice mesh.

This image-based approach offers a significant computational advantage because the operations are confined to two-dimensional binary arrays, which are highly parallelizable and require far less memory than full 3D Boolean operations. Consequently, the computational and memory costs scale with $N^2 \times M$, in contrast to the cubic scaling and superlinear Boolean complexity associated with conventional 3D lattice modeling, allowing efficient infilling of dense lattices in complex geometries. We customized a MATLAB program to implement this algorithm. By synchronizing the slicing thickness and pixel alignment between the lattice unit and the target geometry, the periodicity and continuity of the lattice are maintained throughout the structure, allowing this method to generate manufacturable, high-density lattice infills with minimal computational cost.

## Mechanism of our solution

Conventional VPP cannot reliably print micro-scale pores because resin trapped inside the cavities receives unintended UV exposure from pixel crosstalk and penetration of light into lower regions, which gradually converts partially cured resin into solid polymer. The t-VPP process fundamentally changes this environment by creating a gravity-driven resin flow that continuously removes half-cured resin from the cavity. As illustrated in Fig. 4a, when the plate with printed sample is tilted, the resin inside the cavity experiences a lateral gravitational component that sweeps the trapped material outward, allowing fresh resin to refill the void before each exposure. Our fluid simulation confirms this mechanism: Fig. 4b shows dense flow streamlines passing through the cavity, indicating effective flushing of the pore volume. Fig. 4c presents the velocity distribution along the cavity depth, and Fig. 4d compares velocity profiles across multiple tilt angles ($\theta$ = 10-90 degrees). The results show a nearly linear dependence of velocity on $\sin \theta$. Even at moderate tilts ($\approx 10°$), this shear-driven flow is strong enough to remove the partially cured resin within a single 10 s waiting period, ensuring that each new layer begins with fresh, unexposed resin rather than trapped resin with accumulated exposures (details on fluid-flow simulation can be found in Methods).

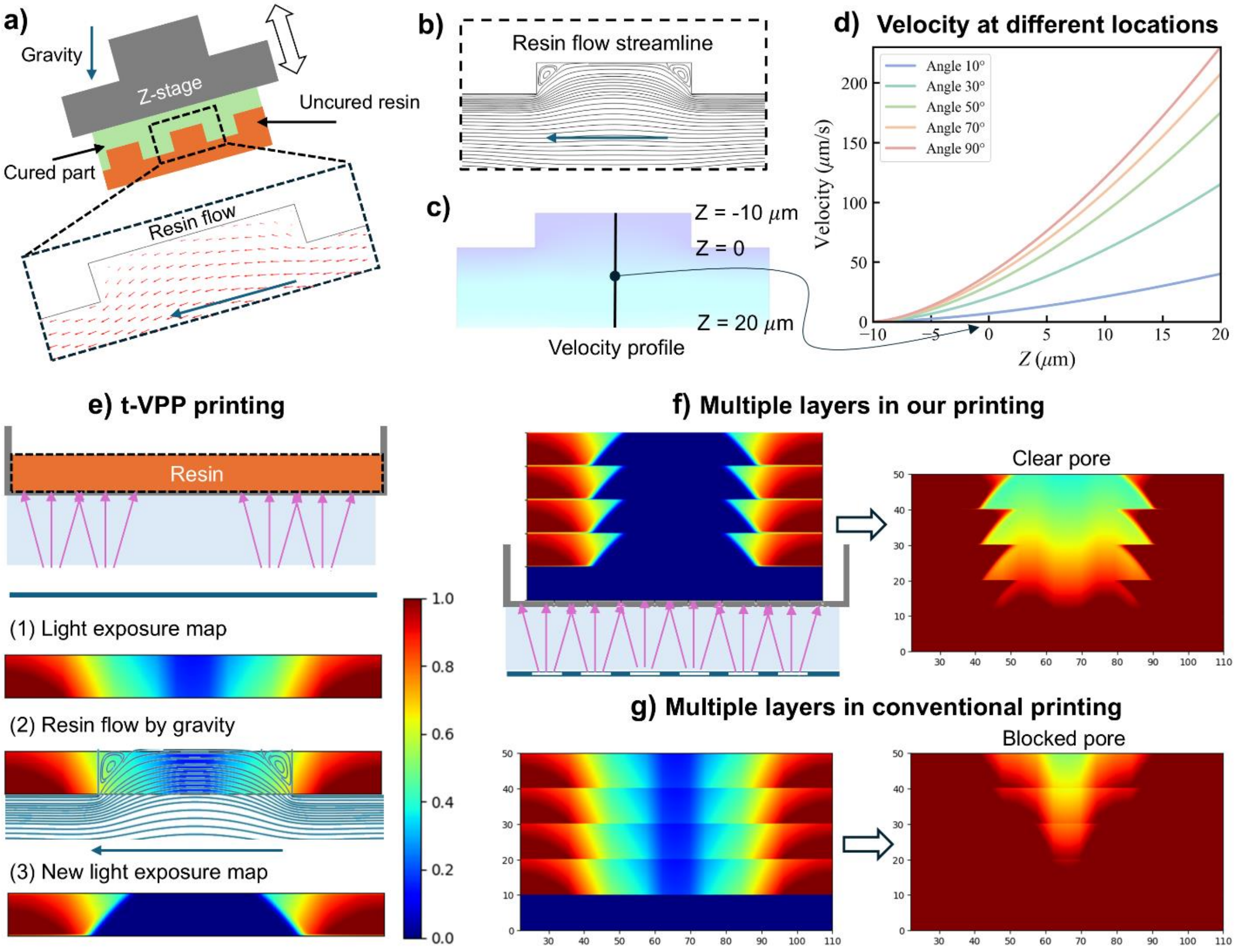

Figure 4. Fluid and optical mechanisms enabling t-VPP to preserve micro-scale pores. (a) Tilted-VPP generates gravity-driven flow that flushes trapped resin from confined pores. (b-d) Fluid simulations showing streamline patterns, velocity profiles, and the increase of flow speed with tilt angle. (e) Optical-dose simulation for a 2-pixel pore: initial exposure map, gravity-driven resin replacement, and the reduced-dose map after refill. (f) In t-VPP, fresh resin prevents multi-layer dose buildup, resulting in a clear pore. (g) In conventional VPP, trapped half-cured resin accumulates exposure and fully cures, blocking the pore.

Replacing the trapped resin fundamentally suppresses the layer-to-layer optical energy accumulation that normally blocks pores. Figure 4e shows the simulated light-exposure map for a 2-pixel-wide pore, accounting for LCD pixel blur and Beer-Lambert absorption within the resin. In conventional printing, this energy distribution accumulates inside the cavity across many layers because the same resin remains in place. But in t-VPP, the resin is actively refreshed. After resin replacement, the next exposure interacts only with fresh, minimally exposed resin, yielding the reduced-dose map. This difference becomes critical over multiple layers: Fig. 4f shows that even when the final layer has all pixels illuminated (a condition that strongly increases downward penetration), the dose accumulated inside the pore remains below the polymerization threshold because the resin is exposed only once before being flushed away. As a result, the pore remains open and sharply defined. In contrast, Fig. 4g demonstrates what occurs in conventional VPP: the half-cured resin trapped inside the cavity continues to receive light from both surrounding pixels and from the downward penetration of the fully-on exposure of the last layer, eventually reaching the critical dose and solidifying the pore.

The effect of tilting can be summarized by a simple flushing criterion: When the lateral resin displacement during the waiting time is on the order of the pore width, trapped resin is effectively refreshed each layer, suppressing dose accumulation and preventing pore closure (Fig. 4b-g), i.e.

$$t_{wait} \geq \frac{w}{v_{drain,(z=0)}},$$

where, $v_{drain,(z=0)}$ is the lateral resin velocity at the pore opening induced by tilting, $t_{wait}$ is the waiting time between exposures, and $w$ is the characteristic pore width.

All the waiting time in our successful prints meets this criterion. By eliminating both the temporal accumulation of UV dose and the physical accumulation of partially cured resin, t-VPP enables reliable printing of ultra-small pores that would otherwise collapse under conventional VPP conditions.

## t-VPP 3D printing of complex lattice structures

To validate the structural fidelity enabled by the t-VPP process, we first examined a cylinder lattice sample designed with micro-scale voids and high overall density (designed 30%). As shown in Fig. 5a, the printed structure exhibits well-defined vertical and lateral pores with minimal distortion. To quantify the internal uniformity, a micro-CT scan was performed throughout the whole structure. In Fig. 5b, the slice at a height of 2.5 mm reveals a highly regular pore arrangement across the entire cross-section, suggesting that the intended architecture is preserved even within the densely packed lattice interior. Based on the reconstructed 3D volume, we computed the local density distribution of the sample (Fig. 5c). The histogram shows a narrow distribution centered around the designed solidity, confirming that the internal material fraction remains spatially consistent. This agreement between the designed and reconstructed density demonstrates that t-VPP not only resolves sub-100-µm voids but also maintains their periodicity over millimeter-scale depths. Detailed scanning parameters, voxel resolution, and segmentation procedures are provided in Methods.

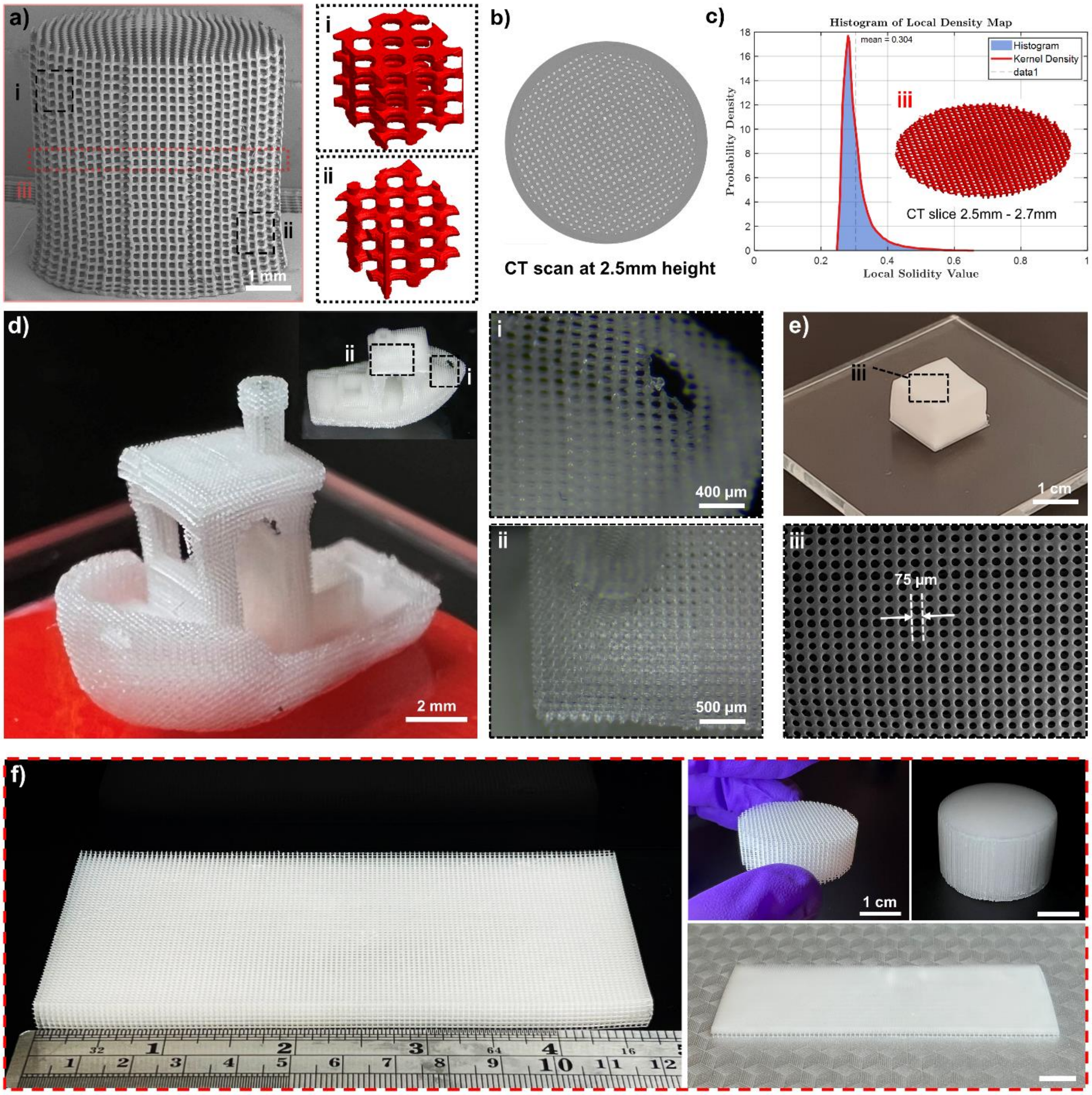

Figure 5. (a) Printed cylindrical lattice sample demonstrating consistent micro-void architecture. Insets show magnified views of the lattice struts and pore geometry (b) Reconstructed micro-CT slice taken at a height of 2.5 mm Micro-CT slice at the height of 2.5 mm across sample (a). (c) Density distribution calculated from the 3D Micro-CT volume, indicating consistent local density throughout the lattice. (d) Porous *Benchy* sample fabricated using the t-VPP method. Insets (i–ii) show enlarged views of the printed lattice features at different regions of the model. (e) A $12 \times 12 \times 12$ $mm^3$ cube sample with a designed pore

size of 75 μm. (f) Large-volume lattice samples printed in different geometries, demonstrating the generality of the t-VPP platform for centimeter-scale lattice fabrication.

To further illustrate the versatility of the method in fabricating complex geometries, a porous *Benchy* benchmark part was fabricated (Fig. 5d). The printed model preserves fine surface details while incorporating continuous micro-void networks throughout the hull, deck, and cabin regions. Magnified views highlight the uniformity of pore size and the absence of over-curing within confined regions. The sample exhibits a homogeneous porous architecture across all faces, demonstrating that the process reliably maintains micro-scale void fidelity even in fully enclosed 3D volumes. Additionally, a $12 \times 12 \times 12$ $mm^3$ cubic lattice with a designed pore size of 75 μm (Fig. 5e) and large-volume lattice samples with different external geometries were successfully printed (Fig. 5f), demonstrating that the t-VPP platform can robustly extend high-fidelity lattice fabrication to centimeter-scale volumes without loss of structural integrity.

## t-VPP 3D printing of architected lattice structures for cellular fluidics

Inspired by the concept of cellular fluidics [40], in which fluid behavior is governed by cellular-scale geometry, we investigated unit-cell-based, three-dimensional architected lattices fabricated by t-VPP as open fluidic media for liquid capture, transport, and patterning. By redesigning the unit cell through slicing, liquid behavior can be programmed directly through geometry, without reliance on enclosed channels. As illustrated in Fig. 6a, the balance between capillary forces and gravity defines a characteristic geometric length scale that determines whether liquid can be stably sustained within a cellular architecture. This regime is observed and investigated in Fig. 6b and Supplementary Video S2, where liquid cannot be retained within the lattices with millimeter-scale pores. By contrast, lattices composed of microscale unit cells exhibit robust liquid confinement, allowing liquid to be stably retained throughout the open cellular network. As shown in Fig. 6c, liquid uniformly occupies the interconnected micro-void network rather than remaining confined to surface wetting. The measured rise height agrees well with analytical predictions based on effective pore diameter (see details in Supplementary Note S3):

$$h = \frac{4\gamma \cos\theta}{\rho g \, D_{h,\mathrm{eq}}}$$

where $D_{h,\mathrm{eq}} = 4A/P$ is the effective hydraulic diameter defined by the cross-sectional void area $A$ and wetted perimeter $P$.

In our approach, capillary behavior is tuned primarily and simply by adjusting the unit-cell size (implemented through the total pixel number in the slicing process), instead of modifying strut diameters. Decreasing the unit-cell size refines the lattice architecture and increases the ratio of wetted perimeter to void area within a fixed cross section, thereby reducing $D_{h,\mathrm{eq}}$ and increasing the capillary-to-gravitational force ratio. This design strategy offers greater manufacturing flexibility and enables access to finer characteristic length scales, which are expected to further enhance capillary performance. Variations in unit-cell topology and relative density can be readily implemented within the same slicing framework and will be explored in our future work. The geometric fidelity and controllability of the t-VPP process further enable cellular fluidic behavior beyond simple periodic lattices. As demonstrated in Fig. 6d, tree-like lattice architectures with branched cellular networks were fabricated while preserving open porosity and microscale void connectivity. These structures exhibit stable liquid retention throughout the branched volume, indicating that capillarity-dominated confinement persists in complex, non-periodic architectures, which shows the potential of cellular fluidics for nature-inspired hierarchical fluid delivery networks.

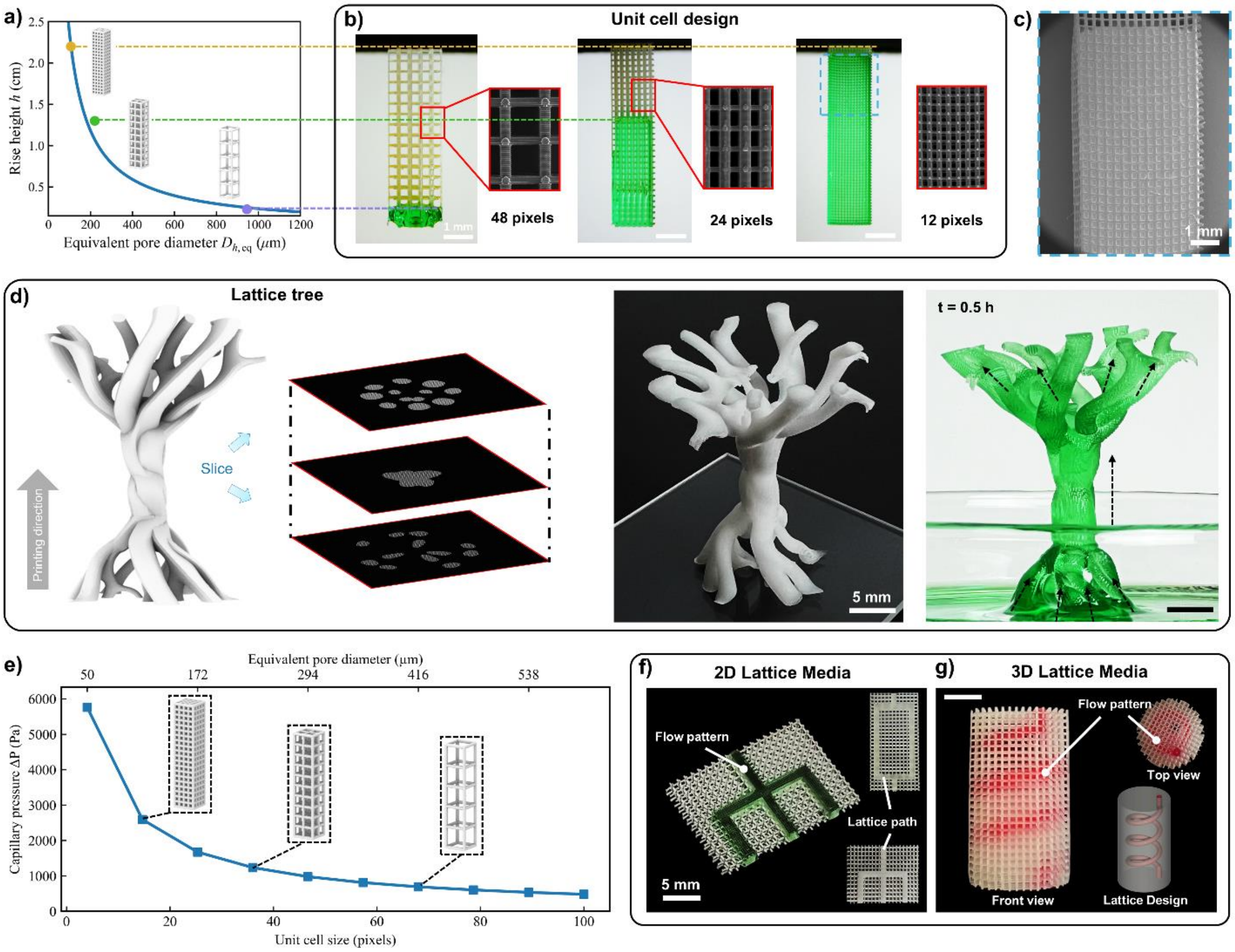

Figure 6. Cellular fluidics enabled by architected lattice structures. (a) Schematic illustration of liquid-lattice interactions governed by capillarity, showing the relationship between effective pore size, capillary rise, and gravitational equilibrium within cellular architectures. (b) Unit-cell design strategies for tuning lattice fluidic behavior. (c) SEM image of the lattice structure after liquid infill. (d) Tree-like lattice architecture fabrication workflow and stable liquid transportation. (e) Capillary pressures in lattice-based cellular fluidic structures, showing reduced confinement with increasing unit cell size. Actively driven continuous flow through a 2D (f) and 3D (g) lattice-based cellular fluidic network (Supplementary Video S3).

Beyond static capillary retention, we further investigated actively driven continuous flow in lattice-based cellular fluidic systems (Figs. 6e-g). Structures incorporating inlet and outlet ports were designed and printed to interface with syringe pumps. When the applied pressure exceeds a critical threshold associated with the capillary retaining force, liquid leaks from the lattice and flow is rerouted away from the intended pathway. This threshold is governed by the local capillary pressure, which depends on the effective curvature radius of the connected pore network:

$$\Delta P_c \approx \frac{2\gamma \cos\theta}{r_{\text{eff}}} \propto \frac{1}{D_{h,\text{eq}}}$$

Systematic variation of the unit-cell size directly modulates the effective pore size and pressure distribution within the lattice. As a result, liquid advances toward regions composed of finer unit cells, where capillary pressure is higher. An example of split channels is shown in Fig. 6f and Supplementary Video S3, in which liquid flow follows the pathway formed by simple cubic cells with a smaller unit-cell size (12 pixels) without escaping into adjacent lattice regions composed of larger unit cells (45 pixels). The ability to design three-dimensional flow paths, such as the helical pathway in Fig. 6g, further demonstrates the flexibility of this approach.

Together, these results establish t-VPP-printed architected lattices as a versatile platform for cellular fluidics, in which both static liquid retention and actively driven flow can be programmed through geometry alone. Unlike conventional microfluidic devices that rely on enclosed channels and predominantly planar fabrication, this unit-cell lattice-based cellular fluidics provides a scalable route to volumetric fluid handling with high geometric freedom. We envision cellular fluidics as a complementary platform to conventional microfluidic technologies, with broad potential across applications including biological liquid handling, cell culture scaffolds, biochemical reactions, soft-matter transport, and engineered living systems. The capability of t-VPP to support fine geometric control further enables the realization of multimaterial heterostructures with spatially programmed functionality, discussed in the following section.

## t-VPP 3D printing of programmable composites with multi-functional materials

To demonstrate the potential applications of t-VPP-printed architected lattices, we further explore their use as programmable composite scaffolds for multifunctional materials. As shown in Fig. 7a, a phase-change material (PCM) was infused into the interconnected lattice network to form a hierarchical composite architecture. The continuous lattice framework serves as a structural backbone that confines the PCM within its interconnected pores, thereby preventing leakage and preserving the macroscopic geometry during repeated solid–liquid phase transitions. During thermal cycling, the lattice provides effective shape stabilization and load-bearing support, mitigating deformation or collapse that typically occurs in bulk or unconstrained PCM systems at elevated temperatures. As a result, the latticed PCM composite achieves high thermal energy storage capacity while simultaneously maintaining structural integrity and dimensional stability, enabling its use in thermally demanding environments where both energy storage and mechanical reliability are required.

Beyond single-material infills, a vascular-inspired printed lattice shows spatially controlled multi-material distribution within an open architecture (Fig. 7b), and a three-dimensional architected lattice cube that serves as a multifunctional scaffold, enables the coupled tailoring of mechanical, biological, and other bulk properties through material-geometry interactions (see Fig. 7c and Supplementary Video S4). These demonstrations motivate the use of high-solidity, microscale porous lattices as a route toward architected meta-composites with improved mechanical integrity relative to sparse porous networks; broader material sets and mechanical metamaterial design will be explored in future work.

In addition to infiltration-based composites, the geometric programmability of t-VPP supports spatially resolved integration of solids and lattices within a single printed part. As shown in Fig. 7d, solid and lattice regions were co-printed with controlled placement and unit-cell selection, enabling flexible mechanical responses from embedded lattice architectures (see Supplementary Video S5). This capability extends to multimaterial patterning at the part level: Fig. 7e shows a representative sample incorporating four infills with distinct properties within a common lattice framework. Finally, lattice-enabled fluidic routing provides a pathway for functional device integration. As shown in Fig. 7f, conductive material was selectively injected along a predefined lattice path to form a programmable conductive network, demonstrating a simple route to geometry-guided conductive architectures for embedded functionalities (see Supplementary Video S6). These examples demonstrate t-VPP-printed architected lattices provide a versatile composite platform in which material functionality is no longer constrained by direct printability but instead introduced through post-print infiltration and spatially defined integration, enabling multimaterial architectures with coupled structural and functional performance. Such architectures suggest opportunities for broader applications spanning thermal, electrical, and biological systems.

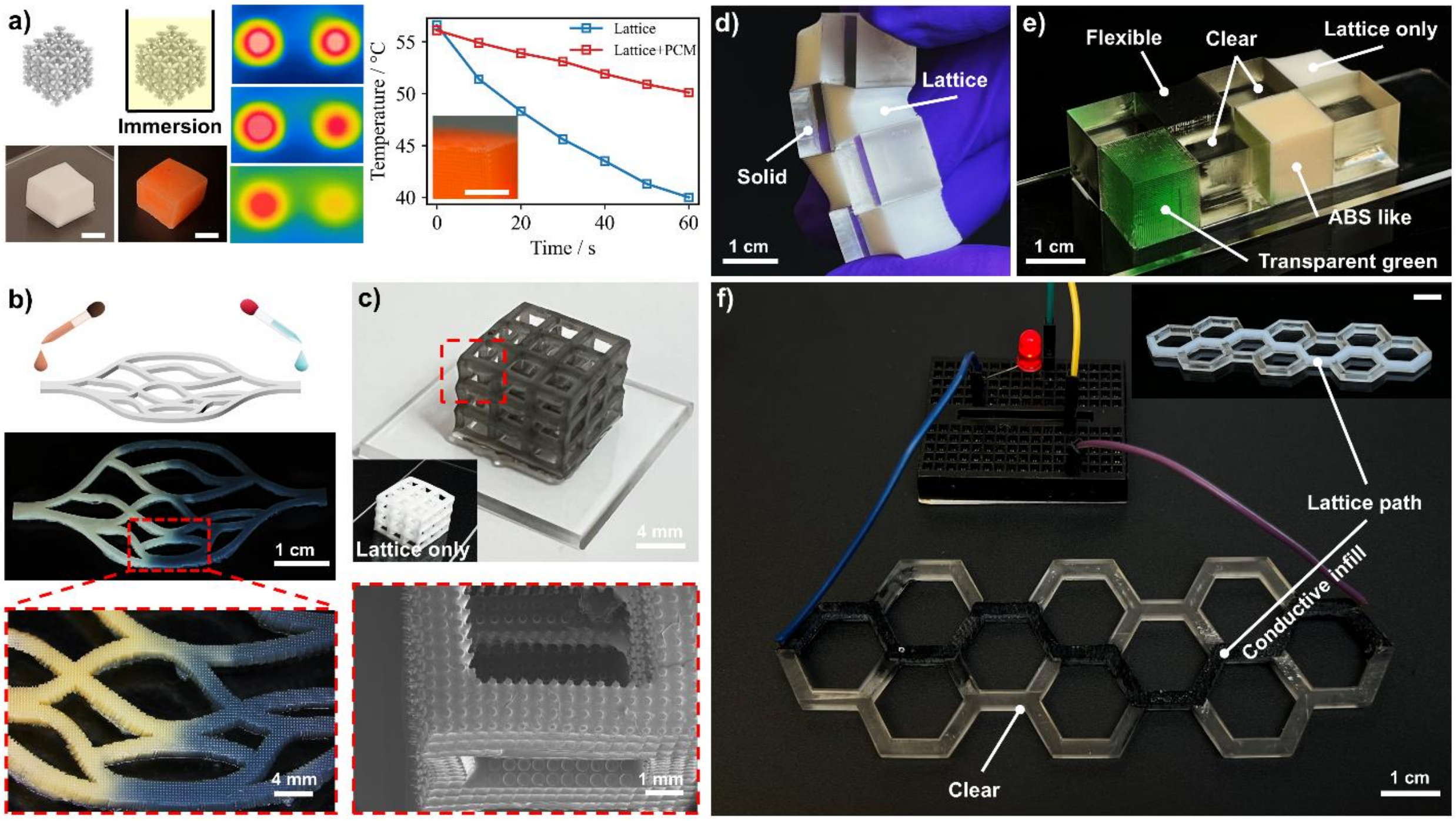

Figure 7. Programmable composite lattices enabled by t-VPP through material infiltration and spatially controlled integration. (a) A PCM-infilled lattice composite. Scale bars, 4 mm. (b) A printed vascular-inspired lattice sample demonstrating multi-material distribution within an open network. (c) Demonstration of a printed three-dimensional cube scaffold infilled with a flexible material and magnified view of the fully infilled structure. (d) A printed solid-lattice component. (e) Demonstration of lattice composite incorporating multiple infills with distinct properties. (f) Demonstration of lattice-guided functional patterning with the conductive material.

## t-VPP 3D printing of graded lattice structures for acoustic absorption

Inspired by the principle of acoustic impedance matching, we employed t-VPP to fabricate a gradient porous absorber (2 in. thick) with spatially varying pore density (pores per inch, PPI) along the sound propagation direction, through systematic adjustment of unit-cell dimensions. Unlike conventional uniform foams, where impedance mismatch at the air-material interface leads to strong surface reflection and limited energy penetration, the proposed gradient lattice foam enables a gradual transition from an air-like entrance layer to a highly dissipative interior region. The testing configuration and printed structure are shown in Fig. 8a and 8b. The unit size decreases stepwise from the incident surface toward the rigid backing plate, forming a spatially programmed impedance profile. The front layer (left) promotes efficient acoustic wave entry by reducing impedance discontinuity, while the back layer (right) enhances viscous and thermal dissipation.

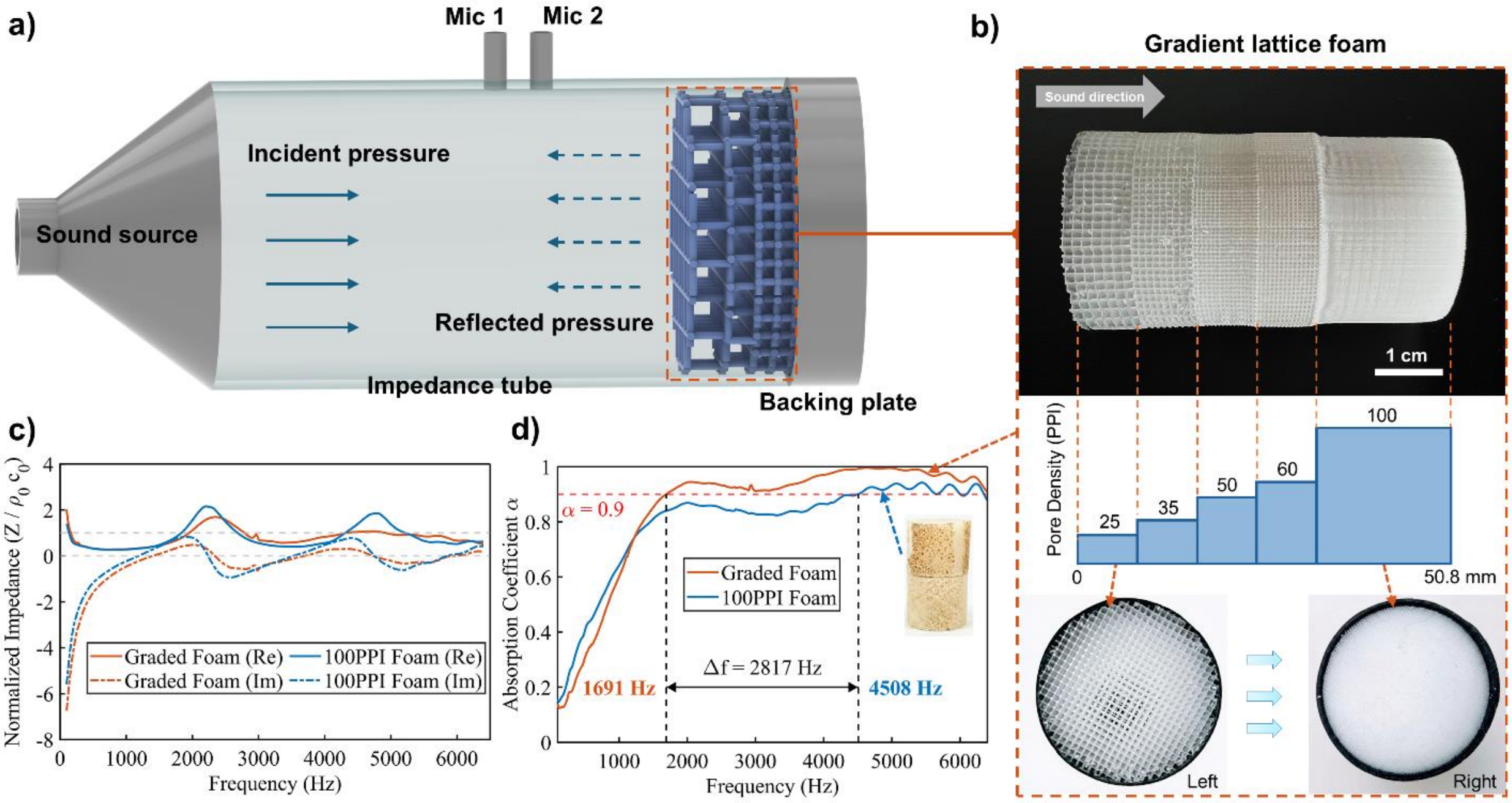

Fig. 8. Experimental setup and acoustic performance of the graded lattice structure. (a) Schematic illustration of the two-microphone impedance tube method for normal-incidence acoustic measurements. (b) Printed graded foam sample fabricated by t-VPP; the inset images compare cross-sectional views of the two ends, highlighting the unit cell contrast between the entrance side (left) and the dissipative side (right). (c) Measured normalized specific acoustic impedance of the graded sample compared with a uniform foam with same thickness. (d) Comparison of the sound absorption coefficient spectra between the graded foam and the uniform commercial foam.

Figure 8c shows the measured normalized specific acoustic impedance. Compared to the uniform commercial foam (100 PPI, 2 in. thick), the gradient lattice foam exhibits an impedance response closer to that of air, particularly in the low- and mid-frequency ranges, which reduces surface reflection and enhances acoustic energy transmission into the porous network. Consistent with this behavior, the gradient design exhibits enhanced sound absorption in impedance tube tests. As shown in Fig. 8d, the gradient sample outperforms the uniform foam over a broad frequency range, achieving an average absorption increase of 0.0895 (10.41%) within the 2.0-5.0 kHz band, as detailed in Method and Supplementary Note S4. Notably, the gradient lattice foam shifts the near-perfect absorption region toward lower frequencies by approximately 2.8 kHz compared to the uniform foam, enabling effective absorption of sound waves with wavelengths about 2.7 times longer. These results demonstrate that t-VPP enables geometry-driven tuning of acoustic performance through spatially graded lattice architectures.

## Discussion

We report a tilted-vat photopolymerization (t-VPP) strategy combined with a unit-cell block design and slicing approach that enables the scalable fabrication of heterogeneous lattice architectures with confined microscale features across a wide range of photocurable resin viscosities. By coordinating resin drainage, optical dose accumulation, and directional growth compensation, the process reliably produces complex lattice geometries with pores down to a two-pixel lateral size while maintaining geometric fidelity over centimeter-scale build areas. Through the combination of analytical modelling, numerical simulations, and experimental validation, the t-VPP method extends the practical resolution limits of common photocuring-based processes while remaining compatible with commercial printers.

Beyond structural fabrication, the heterogeneous lattice architectures enabled by t-VPP function as versatile three-dimensional backbones for functional integration, supporting guided fluid transport, programmable material infiltration, and thickness-efficient acoustic absorption. These results demonstrate the lattice architecture can be leveraged to decouple functionality through controlled porosity, spatial grading, and multimaterial incorporation. Together, this work positions t-VPP as a foundation for next-generation additive manufacturing platforms that bridge structural design and functional material integration through multifunctional heterogeneous lattice systems.

Future efforts will focus on integrating predictive curing models and further refine process windows for sub-pixel features. Additional work will investigate adaptive grayscale exposure and real-time monitoring to dynamically regulate resin refreshment and optical dose. Extending the method to functional resins, graded lattice topologies, and multi-material integrated printing process will broaden the utility of the process in applications that require simultaneous mechanical, thermal, conductive, and acoustic performance.

## Methods

### Materials

Most structures and samples in Fig. 1, Fig. 2, Fig. 5, Fig. 6, and Fig. 7 were printed using a commercial transparent photopolymer resin (Anycubic Clear Resin). Additional commercial resins were printed and evaluated for comparison, including an ABS-like resin (Anycubic), a flexible resin (RESIONE F80), and Phrozen 8K resins. A customized low-viscosity photocurable resin was formulated using 97 wt% 1,6-hexanediol diacrylate (HDDA) as the monomer, 1 wt% phenylbis (2,4,6-trimethylbenzoyl) phosphine oxide as the photoinitiator, and 2 wt% avobenzone as the UV absorber (all from Sigma-Aldrich). The viscosity of each resin and the corresponding printing parameters for about 100 μm pore lattices are summarized in Supplementary Table S3. These resins were also used for multi-functional sample integration in Fig. 7. For cellular fluidic structures shown in Fig. 6, Anycubic transparent green resin and Rit All-Purpose Dye (Nakoma Products LLC) were used. In Fig. 7a, a paraffin wax-based phase-change material (Design International Group, Inc.) with a melting point of approximately 55 °C was used. To enable electrical conductivity in lattice structures (Fig. 7f), PEDOT: PSS solution (3.0-4.0 wt% in $H_2O$, Sigma-Aldrich) was diluted with deionized water and infiltrated into the printed lattice pathways, forming a continuous conductive network after drying. All printed parts were post-processed by rinsing in isopropanol (Sigma-Aldrich) to remove uncured resin.

## t-VPP 3D printer

Two tilted-vat photopolymerization printing configurations were employed, including a fixed-tilt commercial printer and a customized actively controlled tilting system, as shown in Fig. 2a. For the fixed-tilt configuration, a Phrozen Sonic Mini 8K printer purchased from Phrozen Technology Co., Ltd. was used. Fixed tilting angles were implemented by inserting 3D-printed wedge spacers with predefined inclinations beneath the printer, which does not require hardware modification and is compatible with most commercial bottom-up VPP printing systems. Exposure time, layer thickness, unit cell size, and other printing parameters were calibrated to achieve well-defined pores while avoiding overcuring. A waiting time of 0-60 s was introduced after each layer exposure to allow resin trapped within negative features to drain, and different tilting angles were evaluated based on numerical simulation results. Detailed printing parameters for all experiments are provided in Supplementary Table S2. To enable dynamically controlled tilting, a customized printer was developed based on a 22 μm-resolution LCD screen same with the Phrozen Sonic Mini 8K system. Image projection was controlled by a ChiTu L V3 board (Chitu Systems), while an Arduino Mega 2560 was used for motion control and communication with the projection system. The UV light source (405 nm) was configured with the same optical setup and output power as the Phrozen printer, and the light intensity (3.27 mW $cm^{-2}$) was measured using a UV meter purchased from Chitu Systems. In addition to the conventional vertical (z-axis) motion, the building platform was mounted on an additional rotational axis driven by a stepper motor, enabling continuous angular adjustment from 0° to 90°. Multiple position and limit sensors were integrated to ensure repeatable homing and stable angular positioning during printing. The increased angular freedom improves the flexibility of t-VPP printing, enabling the fabrication of a broader range of materials and structural architectures. The gradient acoustic lattice structures with spatially varying pore sizes were also printed as shown in Fig. 8. The building platform was further equipped with a horizontal y-axis linear stage designed to facilitate future multimaterial printing, and the same mechanism was also used for lattice immersion processes to ensure controlled and repeatable material infiltration. The detailed printing process is shown in Supplementary Movie S1.

## Design tools used

3D unit cells, including X-cell, cross-cell, and cubic architectures, were designed using commercial CAD software (SolidWorks and Autodesk Fusion 360). Geometric parameters, such as pillar diameters and hole dimensions, were systematically varied to investigate their effects on print quality and UV light penetration. Complex target geometries, such as cube, cylinder, and Benchy, were also constructed for unit cells infilled processing. Both the unit-cell models and target geometries were exported as STL files and sliced separately in Chitubox to generate layer-wise image data. A self-developed algorithm, implemented in MATLAB (MathWorks), was used to operate on sliced 2D images, infill the target geometries with repeated unit-cell designs, and package the processed sliced image data into vendor-neutral UVJ files with user-defined printing parameters. The generated printing files were further processed and refined using UVtools to convert them into formats compatible with commercial printers. For lattice-solid hybrid samples, partial lattice structures were generated and coupled with solid regions through UVtools. A Python-based control program was developed to coordinate the motion system and printing process for controlled titling system. This integrated workflow combined CAD software, Chitubox, UVtools, and custom-written codes, which enabled a highly controlled design-to-print process for fabricating complex microstructured lattice architectures.

## Post-processing of printed lattice structures

After printing, the lattice specimens underwent a multi-step post-processing procedure to remove uncured resin from the internal pores. The parts were first immersed and sonicated in isopropyl alcohol (IPA) for approximately 6 mins to detach residual material adhered to the struts. Following ultrasonic cleaning, the samples were gently contacted with low-lint Kimtech wipes to draw out trapped solvent through capillary action without deforming the delicate geometry. An air blower was then applied to expel excess liquids from the exterior and near-surface cavities. An additional optional step of repeated IPA rinsing was employed to facilitate residual resin removal from deeper internal regions. To further eliminate remaining solvent, the samples were placed in an oven at 60 °C for 1 h to promote the evaporation. This combined protocol ensured effective resin removal while minimizing mechanical damage to the lightweight lattice structures. All printed samples were post-cured under 405 nm UV light for 1 h. Some lattice samples used in cellular fluidic experiments, were further treated with an air plasma cleaner (Harrick PDC-XG3) for 3 min at a radio-frequency power of 18 W to increase the hydrophilicity.

## Microstructure characterization

Microstructural examination of the printed specimens was conducted using a Teneo Volumescope Scanning Electron Microscopy (SEM). Before imaging, each sample was mounted on conductive stubs with carbon adhesive and coated with a thin platinum layer using a Baltec sputter coater to minimize charging during electron-beam exposure. SEM observations were performed at an accelerating voltage of 5 kV and a beam current of 10 nA, which provided stable contrast for resolving surface features and interlayer interfaces. In addition, a high-magnification digital microscope purchased from Amazon was employed to document mesoscale characteristics. The optical microscope allowed rapid inspection without additional sample preparation and offered a complementary view of structural uniformity across the printed geometry. The combined imaging methods enabled assessment of micro- and mesoscale morphology and supported evaluation of printing fidelity.

## Fluid-flow simulation in COMSOL Multiphysics

To quantify the resin-refreshing capability introduced by the tilted-vat configuration, we performed a laminar-flow simulation in COMSOL Multiphysics. The resin was modeled as an incompressible Newtonian fluid with experimentally measured viscosity, and the cavity geometry corresponded to a 2-pixel-wide pore (44 µm wide and 10 µm deep). A gravity vector was applied at a user-defined tilt angle ($\theta$ = 10°-90°), generating a tangential body force that drives shear flow through the confined pore. The domain included the cured layer at the top and the surrounding uncured resin bath, with no-slip conditions on the solid boundaries and open boundaries elsewhere to allow fluid exchange. COMSOL’s stationary laminar-flow solver was used to compute velocity streamlines and depth-dependent profiles within the pore. The resulting velocity distributions confirmed that the flow speed increases linearly with depth from the cured surface and scales approximately with $\sin \theta$, consistent with analytical predictions for lubrication flow. This model established that within a typical 10s waiting period, resin inside the pore is displaced by tens of micrometers, sufficient to fully remove partially cured resin and refill the cavity with fresh resin before the next exposure.

## Optical dose-accumulation simulation

To evaluate how resin refreshment alters photopolymerization dynamics, we implemented a numerical optical-dose simulation in Python. Each layer’s projected image was represented as a 2D pixel-intensity map with a resolution of 22 µm per LCD pixel. Each projected layer was represented as a 1D pixel map using the physical parameters of the LCD panel: a 22 µm pixel pitch with a 12 µm active emitting region centered inside each pixel, leaving a 10 µm inactive boundary that naturally introduces optical leakage and diffraction blur. Pixel crosstalk was modeled by convolving the binary mask with a Gaussian blur kernel that approximates the LCD subpixel aperture function. Vertical attenuation of UV light into the resin was incorporated using a Beer-Lambert exponential decay model with a measured penetration depth of ~85 µm. For each layer, the local dose field was computed as the product of the convolved intensity map and the depth-dependent attenuation term. In the conventional-printing model, this dose was accumulated across hundreds of layers, representing the exposure experienced by trapped resin. In the tilted-printing model, the resin inside the pore was replaced after each layer; therefore, only the newest layer’s dose contributed to the polymerization of resin within the cavity. By comparing layer-wise and cumulative dose maps, the simulation demonstrated that downward penetration and cross-pixel scattering are sufficient to fully cure trapped resin in conventional VPP, while resin refreshment in t-VPP prevents dose buildup and maintains sub-pixel pores in an uncured state throughout the print.

## Micro-CT scan

Micro-computed tomography was used to non-destructively characterize the internal geometry of the printed lattice structures. All scans were conducted with a ZEISS Xradia 510 Versa 3D X-ray microscope at the Purdue 3D XRM Facility, a system designed for high-resolution imaging of polymeric and composite architectures. The instrument was configured with a 4× objective and detector binning of 1, yielding a 2.5161 µm voxel size within a 5.113 mm field of view. A total of 2401 projections were collected at 50 kV, 4 W, and 10 s exposure per frame without additional filtration. The raw radiographs were reconstructed into three-dimensional volumes using the system’s filtered back-projection algorithm, providing sufficient contrast to resolve individual struts and confined pore spaces. The reconstructed datasets were further processed in MATLAB, where volume rendering and threshold-based segmentation were used to distinguish solid and void regions. From the segmented volumes, the density (solid volume fraction), porosity, and deviations between printed and designed feature dimensions were quantified. This micro-CT analysis enabled accurate assessment of pore fidelity, internal defects, and the overall geometric precision of the high-density lattice structures.

## Capillary rise experiments

To systematically evaluate the effects of pore size and relative density on capillary rise, a series of unit cells were fabricated with different unit cell dimensions and varied geometric designs, including pillar cross-sectional ratios and interlayer gaps (Z-direction), independently. Square-pillar lattice samples were mounted on a vertical stage and slowly lowered into a liquid tank until initial contact between the liquid top surface and the bottom of the lattice. The lattices quickly filled with liquid materials and remained stable at certain height. The detailed process is shown in Supplementary Movie S2. The rise height (h) was measured directly, and the corresponding rise dynamics were recorded. For each lattice design, experiments were conducted in three replicates to ensure reproducibility. The capillary rise behavior in the cellular fluidic structures was interpreted using a force-balance framework that accounts for the competition between gravitational and interfacial adhesion forces, as detailed in Supplementary Note S3. The tree-like architecture and porous media structures were subsequently designed and fabricated to demonstrate the broader applicability of the approach.

## Normal-incidence acoustic characterization

The normal-incidence sound absorption coefficient and the normalized acoustic impedance were characterized using the two-microphone transfer-function method (ASTM E1050-19). The setup consisted of a rigid impedance tube, a broadband sound source, and a digital signal analysis system, as shown in Fig. 8a. A 20 s chirp signal was output via a NI data acquisition card (NI-USB-6363) and amplified by a power amplifier. Two microphones (PCB 378C-01) with a spacing of 20 mm were mounted on the tube wall to measure the sound pressure. The distance between the sample surface and the nearest microphone was fixed at 380 mm. The recorded signals were routed through a signal conditioner (PCB 482C15) before signal processing. To reduce measurement errors, a sensor switching calibration procedure was applied. The transfer functions were measured using a highly absorptive termination in both the standard and switched microphone configurations. A complex calibration factor was obtained and applied to the subsequent measurements. The corrected transfer function was then used to calculate the complex reflection coefficient and to obtain the absorption coefficient and acoustic impedance, as detailed in Supplementary Note S4.